\documentclass[aps,pra,twocolumn,superscriptaddress,showpacs]{revtex4-2}

\usepackage[utf8]{inputenc}

\usepackage{array}
\usepackage{amsmath}
\usepackage{graphicx}
\usepackage{multirow}
\usepackage{epstopdf}
\usepackage{color}
\usepackage{amsfonts}
\usepackage{subfigure}
\usepackage{amssymb}
\usepackage{graphicx}
\usepackage{makecell}
\usepackage[colorlinks,citecolor=blue]{hyperref}
\usepackage{changes}
\newcommand{\onecolm}{
  \end{multicols}
  \vspace{-3.5ex}
  \noindent\rule{0.5\textwidth}{0.1ex}\rule{0.1ex}{2ex}\hfill
}
\newcommand{\twocolm}{
  \hfill\raisebox{-1.9ex}{\rule{0.1ex}{2ex}}\rule{0.5\textwidth}{0.1ex}
  \vspace{-4ex}
  \begin{multicols}{2}
}

\begin{document}

\title{Duality between temporal and spatial scales in the quench dynamics of one-dimensional anisotropic XY model}
\author{Fei Wang}
\affiliation{Institute of Biophysics, Dezhou University, Dezhou 253023, China}
\author{Guoying Liang}
\affiliation{Institute of Biophysics, Dezhou University, Dezhou 253023, China}
\author{Zecheng Zhao}
\affiliation{Institute of Biophysics, Dezhou University, Dezhou 253023, China}
\author{Bao-Ming Xu}
\email{xubaoming2018@dzu.edu.cn}
\affiliation{Institute of Biophysics, Dezhou University, Dezhou 253023, China}
\date{Submitted \today}

\begin{abstract}
We investigate how the non-equilibrium relaxation dynamics in the one-dimensional anisotropic XY model depend on the equilibrium phase, focusing on the quench dynamics where either the transverse field or the anisotropy parameter is suddenly changed. Following the quench, the longitudinal spin-spin correlation function decays exponentially toward its steady-state value, while the entanglement entropy exhibits linear growth. In the steady state, the spin-spin correlation decays exponentially with spatial separation, whereas the entanglement entropy exhibits volume-law scaling, growing linearly with the subsystem size. We find that both the characteristic time scale during relaxation and the characteristic length scale in the steady state strongly depend on the equilibrium phase. In particular, due to the vanishing energy gap at the critical point and the orthogonality across the phase boundary, both the inverse characteristic times and lengths display drastic enhancements when quenched to or across the critical point. This identical phase dependence strongly suggests an intrinsic correspondence between the temporal and spatial scales. Within the quasiparticle picture, we not only provide a unified explanation for the relaxation behaviors of both entanglement and correlation, but more importantly, we successfully establish this profound space-time duality: the temporal relaxation dynamics dictate the steady-state spatial scaling laws, and conversely, the steady-state spatial correlations can reconstruct the dynamical evolution. This duality can serve as an effective tool to evaluate otherwise intractable complex many-body dynamics.
\end{abstract}

\maketitle

\section{Introduction}\label{Intr}

Over the past decades, non-equilibrium dynamics of closed quantum systems has become an intensively studied topic, because ultracold atomic systems offer an ideal setting for exploring such quantum dynamics \cite{Kinoshita2006,Hofferberth2007,Trotzky2012,Meinert2013,Langen2015}. More recently, programmable quantum devices based on various types of physical qubits have achieved experimental access to probing the real-time dynamics of closed quantum many-body systems \cite{Fauseweh2024,Mueller2023,Smith2019,Lin2021}. Central questions in this field concern the nature of relaxation of isolated quantum many-body systems \cite{Deutsch1991,Rigol2008,Vidmar2016,Mori2018,Mallayya2019,Borgonovi2016,Alessio2016,Ueda2020,Altman2018} and non-equilibrium phase transition emerged during this relaxation process \cite{Chertkov2023,Dagvadorj2015,Fruchart2021,Torre2010,Wheeler2025,Aoki2014,Fitzpatrick2017}. Among the diverse avenues to induce such far-from-equilibrium dynamics, a quantum quench---where Hamiltonian parameters are suddenly changed---is one of the most fundamental protocols, driving the system into highly excited states and inducing complex time evolution \cite{Mitra2018}. 

A particularly powerful framework to describe the universal behavior emerging after a quantum quench is through the spreading of correlations \cite{Essler2016}. It is well known that, following a quantum quench in a one-dimensional integrable system, the connected transverse spin–spin correlation exhibits power-law decay in time \cite{Calabrese2012a,Calabrese2012b}, while the longitudinal spin–spin correlation decays exponentially \cite{Calabrese2011,Blass2012}. More recently, it was shown that the asymptotic behavior of the fermionic two-point correlation function approaching the steady value in the long-time limit---specifically, the difference between its value at time $t$ from its steady state value, which scales as $t^{-\mu}$---characterizes a type of dynamical quantum phase transition whose universality class is claimed to be determined by the exponent $\mu$ \cite{Sen2016,Sarkar2020,Aditya2022,Makki2022,Ramos2023,Zou2023,Ding2025,Cao2024}. In the long-time limit, the steady values of the spin-spin correlation decay exponentially with distance \cite{Calabrese2012a,Calabrese2012b}, which can be described by generalized Gibbs ensembles (GGE) \cite{Rigol2007,Essler2012}. 

Another common way to characterize non-equilibrium universality is through the growth of entanglement entropy following quantum quenches \cite{Calabrese2005,DeChiara2006}. The entanglement entropy originates from entanglement between the subsystem and its complement. Time evolution typically generates correlations between subsystems as time goes on, resulting in the growth of entanglement entropy and eventually saturates to a value proportional to the subsystem size \cite{Kim2013,Nahum2017}, whose time dependence reflects the nature of the system. Specifically, integrable models exhibit linear growth \cite{Calabrese2005,DeChiara2006}; nonintegrable models show linear growth much faster than energy diffusion \cite{Kim2013}; disordered systems following a quench display logarithmic growth from an unentangled initial state \cite{Serbyn2013} and a double-logarithmic growth \cite{Igloi2012,Zhao2016}; many-body localized systems exhibit unbounded logarithmic growth \cite{Bardarson2012}; and long-range interacting spin systems show slow logarithmic growth \cite{Lerose2020}. These features enable one to distinguish quantum phases through entanglement entropy dynamics.

The qualitative features of the relaxation dynamics for both two-point correlation functions and entanglement entropy can be explained within the quasiparticle picture \cite{Calabrese2005,DeChiara2006,Rieger2011}. A sudden quench injects an extensive amount of energy into the system, generating quasiparticles that propagate ballistically in the noninteracting limit. As these quasiparticles travel, they continuously establish entanglement over increasingly larger spatial regions. Specifically, the entanglement entropy of a subsystem is proportional to the number of entangled quasiparticle pairs—created at the same spatial point—that are shared across the subsystem boundary (i.e., one partner inside and the other outside). Furthermore, entangled quasiparticles arriving simultaneously at two points separated by a distance induce connected correlations between the local observables at these locations \cite{Calabrese2006,Cevolani2018,Kaneko2023}. Although the relaxation dynamics of both two-point correlation functions and entanglement entropy have been well characterized within the quasiparticle picture, a comprehensive comparison of them is of fundamental importance and remain less explored. Crucially, this raises a profound question: how are these non-equilibrium relaxation behaviors fundamentally tied to the equilibrium phase transition, and what underlying mechanisms govern this connection? 

To address this issue, we perform a systematic study of the propagation of correlations and entanglement entropy in the anisotropic XY model, a paradigmatic noninteracting many-body quantum system in one spatial dimension. Following a sudden quench of either the transverse field or the anisotropic parameter, the longitudinal spin-spin correlation function decays exponentially towards its steady-state value, while the entanglement entropy grows linearly. In the steady state, the spin-spin correlation decays exponentially with spatial separation, whereas the entanglement entropy exhibits a volume-law scaling, growing linearly with the subsystem size. The relaxation dynamics of both observables depend strongly on the equilibrium phase. Specifically, their relaxation rates reach their maxima when the system is quenched to or across the critical point. Within the quasiparticle picture, we provide a unified explanation for the relaxation dynamics of the correlation function and entanglement entropy, their steady-state behavior, and their intrinsic dependence on the equilibrium quantum phase transition. Furthermore, we establish a profound space-time duality: the temporal relaxation dynamics completely dictate the steady-state spatial scaling laws, and conversely, the steady-state spatial correlations can be used to reconstruct the dynamical evolution, providing a powerful tool to evaluate otherwise intractable complex many-body dynamics. This exact equivalence has recently been successfully employed to reconstruct complex many-body dynamics directly from equilibrium statistics \cite{Alba2017,Alba2018}.

This paper is organized as follows. In Sec. \ref{XY Model}, we introduce the one-dimensional XY model and provide its exact solution. Sec. \ref{Field_quench dynamics} presents a study of the transverse-field quench dynamics in the XY model. In Sec. \ref{Gamma_quench dynamics}, we discuss the anisotropic-parameter quench dynamics. Sec. \ref{light_cone} provides a unified understanding of both quench dynamics based on the light-cone framework and establishes a profound space-time duality. Finally, Sec. \ref{Conclusions} closes the paper with some concluding remarks.

\begin{figure*}
\begin{center}
\includegraphics[width=15cm]{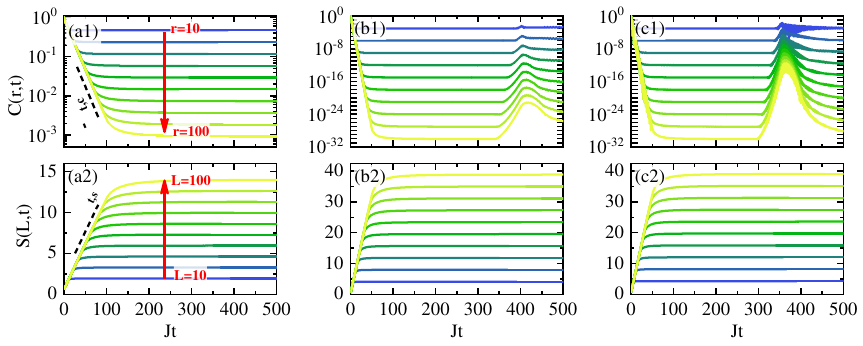}
\caption{(Color online) Quench dynamics of the correlation function (a1-c1) and entanglement entropy (a2-c2) for different quench protocols, with the post-quench system in the FM phase at $\lambda_f=0.5$ (a1,a2), at the critical point $\lambda_f=1$ (b1,b2), and in the PM phase at $\lambda_f=1.5$ (c1,c2). The other parameters are fixed at $\lambda_i=0$ and $\gamma=1$.}
\label{fig1}
\end{center}
\end{figure*}

\section{one-dimensional XY model}\label{XY Model}
We consider the one-dimensional XY model, whose Hamiltonian is
\begin{equation}\label{}
  \hat{H}=-\frac{J}{2}\sum_{j=1}^{N}\biggl[\frac{1+\gamma}{2}\hat{\sigma}_j^x\hat{\sigma}_{j+1}^x
  +\frac{1-\gamma}{2}\hat{\sigma}_j^y\hat{\sigma}_{j+1}^y+\lambda\hat{\sigma}_j^z\biggr],
\end{equation}
where $\hat{\sigma}^{\alpha}_{j}$ $(\alpha=x,y,z)$ is the spin-1/2 Pauli operator at lattice site $j$, and periodic boundary conditions are imposed as $\hat{\sigma}^{\alpha}_{N+1}=\hat{\sigma}^{\alpha}_{1}$. Here we consider only even $N$. $J$ is the longitudinal spin-spin coupling, and we set $J=1$ as the overall energy scale without loss of generality. The parameter $\gamma$ governs the anisotropic coupling between spins along the $x$ and $y$ directions, and $\lambda$ is a dimensionless parameter measuring the strength of the transverse field relative to the longitudinal spin-spin coupling. 

The competition between the anisotropic and magnetic couplings leads to a rich ground-state phase diagram, in which several distinct phases are separated by quantum phase transitions. The quantum phase transition from the ferromagnetic phase (FM) to the paramagnetic phase (PM), driven by the transverse field $\lambda$, is called the Ising transition, with quantum critical point $\lambda_c = 1$. On the other hand, driven by the anisotropy parameter $\gamma$, the quantum phase transition between the two FM phases—with magnetic ordering along the $x$ and $y$ directions, respectively—is called the anisotropic transition, with critical point $\gamma_c = 0$. In fact, for $\lambda < 1$, the ground state of the system at $\gamma = 0$ is in the Luttinger liquid (LL) phase \cite{Dutta2010}. The main goal of this paper is to investigate the universal behaviors that these quantum phase transitions and critical phenomena exhibit during quench dynamics.

This model is integrable and can be mapped onto a system of free fermions and thus solved exactly. Applying the Jordan-Wigner and Fourier transformations converts the Hamiltonian from spin operators into spinless fermionic operators \cite{Lieb1961}:
\begin{equation}\label{Hamiltonian}
\hat{H}=\sum_{k>0}
\begin{pmatrix} \hat{c}^\dag_{k} & \hat{c}_{-k} \end{pmatrix}
\begin{pmatrix} -\lambda-\cos k &-i\gamma\sin k \\ i\gamma\sin k & \lambda+\cos k\end{pmatrix}
\begin{pmatrix} \hat{c}_{k} \\ \hat{c}^\dag_{-k} \end{pmatrix},
\end{equation}
where $\hat{c}_{k}$ and $\hat{c}^\dag_{k}$ are, respectively, fermion annihilation and creation operators for mode $k=(2n-1)\pi/N$ with $n=1,2,\cdots, N/2$, corresponding to antiperiodic boundary conditions when $N$ is even. Thus, the system Hamiltonian can be written as $\hat{H}=\sum_{k>0}\hat{H}_k$. The detailed derivation for the diagonalization of 1D XY model is provided in Appendix \ref{SecA}. Each $\hat{H}_k$ acts on the two-dimensional Hilbert space spanned by $\{\hat{c}_{k}^\dag \hat{c}^\dag_{-k}|0\rangle,|0\rangle\}$, where $|0\rangle$ is the vacuum of the Jordan-Wigner fermions, and is represented in this basis by the $2\times2$ matrix
\begin{equation}\label{Hamiltonian_k}
\hat{H}_k=
\begin{pmatrix} 
-\lambda-\cos k &-i\gamma\sin k \\ 
i\gamma\sin k & \lambda+\cos k
\end{pmatrix}.
\end{equation}

Its ground-state energy is
\begin{equation}\label{ground energy}
 \varepsilon_k^-=-\varepsilon_k\equiv-\sqrt{(\lambda+\cos k)^2+(\gamma\sin k)^2},
\end{equation}
with the corresponding eigenvector
\begin{equation}\label{}
|g_{k}\rangle=\biggl[\cos\frac{\theta_k}{2}+i\sin\frac{\theta_k}{2}\hat{c}^\dag_{k}\hat{c}^\dag_{-k}\biggr]|0\rangle,
\end{equation}
where $|0\rangle$ is the vacuum state. The angle $\theta_k$ is determined by $\tan\theta_k=\gamma\sin k/(\lambda+\cos k)$.

At time $t < 0$, the system is prepared in the ground state
\begin{equation}\label{}
|G\rangle=\bigotimes_{k>0}|g_{k}\rangle.
\end{equation}
At time $t=0$, the transverse field is suddenly quenched from $\lambda_i$ to $\lambda_f$, or the anisotropy parameter is suddenly quenched from $\gamma_i$ to $\gamma_f$. We assume that the quench is so sudden that the state of the system has no time to change. After the quench, the state $|\psi(t)\rangle$ at time $t$ is given by
\begin{equation}\label{}
|\psi(t)\rangle=e^{-i\hat{H}^ft}|G\rangle=\bigotimes_{k>0}e^{-i\hat{H}^f_kt}|g_{k}\rangle,
\end{equation}
where $\hat{H}^f$ is the post-quench Hamiltonian and $\hat{H}^f_k$ is the post-quench two-level Hamiltonian for modes $k$ and $-k$.

A great deal more information about phase transition may be obtained by investigating the longitudinal spin-spin correlation function \cite{Lieb1961}
\begin{equation}\label{}
  C(r,t)=\langle\psi(t)|\hat{\sigma}_l^x\hat{\sigma}_{l+r}^x|\psi(t)\rangle,
\end{equation}
In addition, entanglement is appointed to play a central role in understanding quantum phase transitions \cite{Vidal2003}. The entanglement entropy is defined as
\begin{equation}\label{}
  S(L,t)=-\mathrm{Tr}[\hat{\rho}_L(t)\ln\hat{\rho}_L(t)],
\end{equation}
where $\hat{\rho}_L(t)=\mathrm{Tr}_{\bar{L}}[|\psi(t)\rangle\langle\psi(t)|]$ is the reduced density matrix of a block of $L$ spins, obtained by tracing out the degrees of freedom in the rest of the system. Detailed derivations of these quantities are provided in the Appendixes \ref{SecB} and \ref{SecC}.

\begin{figure}
\begin{center}
\includegraphics[width=8cm]{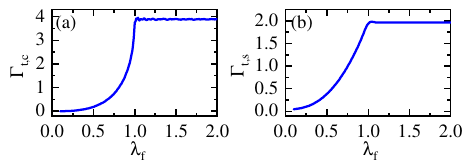}
\caption{(Color online) The decay rate of the correlation function (a) and the growth rate of the entanglement entropy (b) as the functions of post-quench field $\lambda_f$. The other parameters are fixed at $\lambda_i=0$ and $\gamma=1$.}
\label{fig2}
\end{center}
\end{figure}

\section{The transverse-field quench dynamics}\label{Field_quench dynamics}
We first investigate the transverse-field quench dynamics, in which the transverse field is suddenly quenched from \(\lambda_i=0\) to \(\lambda_f>0\), while the anisotropic parameter is held constant at \(\gamma=1\). We focus on three quench protocols in which the post-quench system lies in the FM phase (\(\lambda_f<1\)), at the critical point (\(\lambda_f=1\)), and in the PM phase (\(\lambda_f>1\)). The quench dynamics of the correlation function and the entanglement entropy are shown in Fig. \ref{fig1}. Fig. \ref{fig1} reveals that, in all cases, the correlation function initially decays to a steady-state value \(C_{sat}(r)\), whereas the entanglement entropy grows to a steady-state value \(S_{sat}(L)\). Further numerical calculations over extended evolution times indicate that they do not simply remain at these steady states; instead, they exhibit periodic small-amplitude revivals (for the correlation function) and dips (for the entanglement entropy). Since the emergence of these features requires significantly extended evolution times, they are not fully captured in the figure. Our primary focus is on the decay rate of the correlation function, the growth rate of the entanglement entropy, and their respective steady-state values [\(C_{sat}(r)\) and \(S_{sat}(L)\)], as analyzing these quantities provides crucial insights into the underlying physics.

To characterize these dynamical features quantitatively, we analyze their temporal evolution during the relaxation stage. In this stage, the correlation function exhibits exponential temporal decay, whereas the entanglement entropy exhibits linear growth, as described by
\begin{equation}\label{Ct_and_St}
\begin{split}
C(r,t) &=C(r,0)e^{-\Gamma_{t,c}t}, \\
S(L,t) &=S(L,0)+\Gamma_{t,s} t,
\end{split}
\end{equation} 
where \(\Gamma_{t,c}\) is the temporal decay rate of the correlation and \(\Gamma_{t,s}\) is the temporal growth rate of the entanglement entropy. 

Why does the correlation function decay exponentially while the entanglement entropy increases linearly? To reveal the underlying physical mechanism, we analyze the quench-induced dynamics. Initially, the system resides in the ground state of the pre-quench Hamiltonian. Upon quenching, the system begins to evolve because this initial state becomes a coherent superposition of the post-quench eigenstates. At \(t=0\), the constituent eigenstates of all modes share an identical initial phase. As time evolves, due to the nonlinear dispersion relation, different momentum modes accumulate relative phases at different rates. This continuous phase mismatch leads to destructive interference (dephasing), driving the exponential decay of the correlation function. Concurrently, this dynamical process continuously generates entanglement between spatially separated spins. The entanglement entropy, obtained by tracing out the environment, quantifies the non-local quantum correlations across the block boundary. As the system evolves, the number of non-local correlations spanning the boundary continuously increases, leading to a linear growth of entropy.

A comparison of panels (a1)-(c1) and (a2)-(c2) in Fig. \ref{fig1} reveals that both the decay rate \(\Gamma_{t,c}\) and the growth rate \(\Gamma_{t,s}\) depend strongly on the quench protocol: they are relatively small for quenches within the FM phase (\(\lambda_f < 1\)), but increase notably for quenches to the critical point (\(\lambda_f = 1\)) or into the PM phase (\(\lambda_f > 1\)). To quantitatively demonstrate this dependence, we plot \(\Gamma_{t,c}\) and \(\Gamma_{t,s}\) as functions of the post-quench field \(\lambda_f\) in Fig. \ref{fig2}. It can be seen that both \(\Gamma_{t,c}\) and \(\Gamma_{t,s}\) increase monotonically with \(\lambda_f\) and rapidly reach their respective maximum values at the critical point (\(\lambda_f = 1\)). As the quench is driven further into the PM phase (\(\lambda_f > 1\)), they plateau near these maximum values and remain nearly constant. These behaviors of both characteristic time scales serve as dynamical signatures of the quantum phase transition.

The pronounced dependence of \(\Gamma_{t,c}\) and \(\Gamma_{t,s}\) on \(\lambda_f\) can be understood through the spectral properties of the system. The rates \(\Gamma_{t,c}\) and \(\Gamma_{t,s}\) are collectively determined by the spectral properties, including the population of excited states and the variance (bandwidth) of their energy spectrum. At the critical point, the energy gap closes. When the system is quenched to the critical point, the vanishing energy gap dramatically enhances the excitation probabilities and markedly broadens the effective energy spectrum, thereby substantially enhancing both \(\Gamma_{t,c}\) and \(\Gamma_{t,s}\). As the quench is driven deeper into the PM phase, the initial ferromagnetic state becomes increasingly orthogonal to the post-quench ground state. This orthogonality strongly favors the excitation of highly energetic states and significantly broadens the energy spectrum, driving both \(\Gamma_{t,c}\) and \(\Gamma_{t,s}\) to their maximum values. Once this orthogonal condition is fully established beyond the critical point, both the population of excited states and their spectral bandwidth become nearly invariant with respect to further increases in \(\lambda_f\). Consequently, \(\Gamma_{t,c}\) and \(\Gamma_{t,s}\) are locked at their maximum values, leading to the observed plateau in Fig. \ref{fig2}.

\begin{figure}
\begin{center}
\includegraphics[width=8cm]{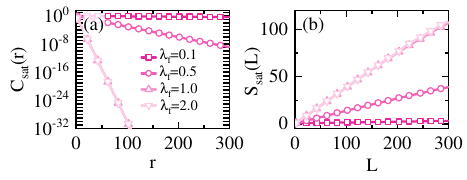}
\caption{(Color online) The spatial scaling laws of the steady-state correlation function (a) and the entanglement entropy (b) under various quench protocols. The other parameters are fixed at $\lambda_i=0$ and $\gamma=1$.}
\label{fig3}
\end{center}
\end{figure}

We now turn to the spatial scaling laws of the steady-state correlation function \(C_{sat}(r)\) and the entanglement entropy \(S_{sat}(L)\) under various quench protocols, as illustrated in Fig. \ref{fig3}. With the exception of extremely weak quenches, all protocols cause the correlation function to decay exponentially with the spatial separation and the entanglement entropy to grow linearly with the block size (satisfying the volume-law scaling), as described by
\begin{equation}\label{eq:spatial_scaling}
\begin{split}
C_{sat}(r) &=C_{sat}(1) e^{-\Gamma_{r,c}r}, \\
S_{sat}(L) &=S_{sat}(1)+\Gamma_{L,s}L,
\end{split}
\end{equation}
where \(\Gamma_{r,c}\) is the spatial decay rate of the correlation and \(\Gamma_{L,s}\) is the spatial growth rate of the entanglement entropy.  

\begin{figure}
\begin{center}
\includegraphics[width=8cm]{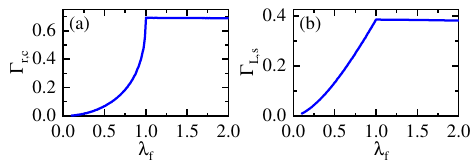} 
\caption{(Color online) The spatial rates (a) \(\Gamma_{r,c}\) and (b) \(\Gamma_{L,s}\) as functions of the post-quench field \(\lambda_f\). The other parameters are fixed at \(\lambda_i=0\) and \(\gamma=1\).}
\label{fig4}
\end{center}
\end{figure}

Both \(\Gamma_{r,c}\) and \(\Gamma_{L,s}\) exhibit a strong dependence on the quench protocol, as shown in Fig. \ref{fig4}. For an extremely weak quench (e.g., \(\lambda_f = 0.1\)), the system nearly retains its initial state, yielding a very weak \(\Gamma_{r,c}\) (signifying the survival of long-range correlations) and a very weak \(\Gamma_{L,s}\) (indicating negligible entanglement generation). As the quench strength \(\lambda_f\) increases, both \(\Gamma_{r,c}\) and \(\Gamma_{L,s}\) are monotonically suppressed. As the system approaches the critical point (\(\lambda_f = 1\)), due to the vanishing of the energy gap, \(\Gamma_{r,c}\) and \(\Gamma_{L,s}\) sharply increases to their maximum. Quenching further into the PM phase (\(\lambda_f > 1\)) maintains these maximum due to the orthogonality between the pre- and post-quench ground states, leading to a scale-invariant regime where the spatial scaling laws of both observables remain unchanged for further increases in \(\lambda_f\).

\begin{figure*}
\begin{center}
\includegraphics[width=15cm]{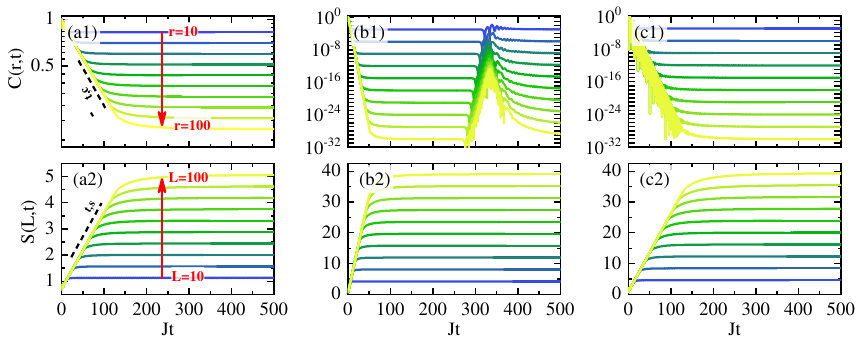}
\caption{(Color online) Quench dynamics of the correlation function (a1-c1) and entanglement entropy (a2-c2) for different quench protocols, with the post-quench system in the FM$_x$ phase at $\gamma_f=0.6$ (a1,a2), at the critical point $\gamma_f=0$ (b1,b2), and in the FM$_y$ phase at $\gamma_f=-0.6$ (c1,c2). The other parameters are fixed at $\lambda=0$ and $\gamma_i=1$.}
\label{fig5}
\end{center}
\end{figure*}

It is highly instructive to compare the spatial rate behavior (Fig. \ref{fig4}) with the temporal rate behavior (Fig. \ref{fig2}). Visually, the temporal rates (\(\Gamma_{t,c}\) and \(\Gamma_{t,s}\)) and the spatial rates (\(\Gamma_{r,c}\) and \(\Gamma_{L,s}\)) exhibit strikingly similar profiles: all of them display a drastic enhancement at the critical point and subsequently plateau in the PM phase. However, a subtle but profound difference exists for both kinds of rates in the FM phase (\(\lambda_f < 1\)). While all rates increase with \(\lambda_f\), the temporal rates increases more steeply than their corresponding spatial rates. This discrepancy becomes more pronounced in the anisotropic parameter quench dynamics, implying that there is still an underlying mechanism to be explored, which will be discussed later.

\section{The anisotropic-parameter quench dynamics}\label{Gamma_quench dynamics}
To further examine the universality of these dynamical features, we investigate the anisotropic-parameter quench dynamics, where \(\gamma\) is suddenly quenched from \(\gamma_i=1\) to \(\gamma_f<1\), while the transverse field is held constant at \(\lambda=0\). We focus on three protocols: the post-quench system in the FM\(_x\) phase (\(1>\gamma_f>0\)), at the critical point (\(\gamma_f=0\)), and in the FM\(_y\) phase (\(0>\gamma_f>-1\)). The dynamics is shown in Fig. \ref{fig5}. Remarkably, analogous to the transverse-field quenches, the correlation function still exhibits exponential temporal decay, \(C(r,t)=C(r,0)e^{-\Gamma_{t,c}t}\), and the entanglement entropy exhibits linear growth, \(S(L,t)=S(L,0)+\Gamma_{t,s}t\), accompanied by the same periodic revivals and dips at extended times.

\begin{figure}
\begin{center}
\includegraphics[width=8cm]{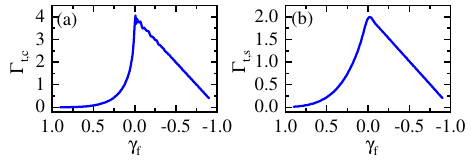}
\caption{(Color online) The decay rate of the correlation function (a) and the growth rate of the entanglement entropy (b) as functions of the post-quench anisotropic parameter \(\gamma_f\). The other parameters are fixed at \(\lambda=0\) and \(\gamma_i=1\).}
\label{fig6}
\end{center}
\end{figure}

The temporal scaling behaviors are quantified in Fig. \ref{fig6}. In the FM\(_x\) phase (\(\gamma_f>0\)), both \(\Gamma_{t,c}\) and \(\Gamma_{t,s}\) increase monotonically with \(\gamma_f\) and rapidly reach their maxima at the critical point (\(\gamma_f=0\)), due to the vanishing of the energy gap. However, as the quench is driven further into the FM\(_y\) phase (\(\gamma_f < 0\)), a starkly different behavior emerges: the temporal rates \(\Gamma_{t,c}\) and \(\Gamma_{t,s}\) continuously and linearly decrease with \(\gamma_f\). This is in sharp contrast to the plateau behavior observed in the transverse-field quench (Fig. \ref{fig2}). 

\begin{figure}
\begin{center}
\includegraphics[width=8cm]{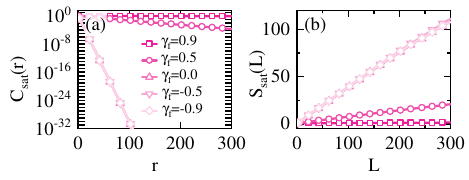}
\caption{(Color online) The spatial scaling laws of the steady-state correlation function (a) and the entanglement entropy (b) under various anisotropic-parameter quench protocols. The other parameters are fixed at \(\lambda=0\) and \(\gamma_i=1\).}
\label{fig7}
\end{center}
\end{figure}

The spatial scaling laws for this quench protocol are shown in Fig. \ref{fig7}, exhibiting the same exponential decay and volume-law forms: \(C_{sat}(r)=C_{sat}(1)e^{-\Gamma_{r,c}r}\) and \(S_{sat}(L)=S_{sat}(1)+\Gamma_{L,s}L\). Remarkably, the spatial rates behave completely differently from their temporal counterparts in the inter-phase regime. As shown in Fig. \ref{fig8}, while \(\Gamma_{r,c}\) and \(\Gamma_{L,s}\) reach their maxima at the critical point, they immediately lock onto a constant plateau as the system enters the FM\(_y\) phase (\(\gamma_f < 0\)), dictated by the orthogonal saturation.

A comprehensive comparison between the results of both two quench protocols (transverse-field and anisotropic-parameter quenches) is highly instructive. Their fundamental dynamical forms remain strictly identical: during the early relaxation stage, the correlation function universally exhibits exponential temporal decay, while the entanglement entropy universally displays linear growth. In the long-time steady state stage, the correlation function decays exponentially with spatial separation, and the entanglement entropy grows linearly with block size, satisfying the volume-law scaling. Yet, examining the associated temporal and spatial rates reveal a nuanced picture. For intra-phase quenches (\(\lambda_f<1\) or \(\gamma_f>0\)), the temporal and spatial rates exhibit highly similar profiles, i.e., they all increase with quench strength. For inter-phase transverse-field quenches (\(\lambda_f > 1\)), their synchronized behavior is preserved: both the temporal and the spatial rates lock into constant plateaus. However, the inter-phase anisotropic quench into the FM\(_y\) phase (\(\gamma_f < 0\)) breaks this pattern completely. Here, the spatial rate still locks into a constant plateau, whereas the temporal rate continuously decrease linearly. This stark contrast raises some fundamental questions: First, what is the underlying physical mechanism that universally governs the identical dynamical forms of correlation and entanglement across different quench protocols? Second, given this identical mechanism, what is the intrinsic relationship between the temporal rates and the spatial rates? Third, why do they remain synchronized in both intra-phase and transverse-field inter-phase regimes, yet completely decouple in the anisotropic inter-phase regime? To answer these questions and uncover the universal mechanism, we turn to the quasiparticle propagation and space-time duality in the following section.

\section{The quasiparticle propagation and space-time duality}\label{light_cone}
Notably, a careful examination reveals that, for all quenches, the relaxation time of the correlation function for spins separated by a distance \(r\) is equal to that of the entanglement entropy for a block of the same size (i.e., \(L=r\)). For example, under the quench protocol \(\lambda_i=0 \to \lambda_f=0.5\), the correlation function for spins with a separation of \(r=100\) reaches its steady state at \(t\approx100J^{-1}\) (see the yellow curve in panel (a1) of Fig. \ref{fig1}). This coincides exactly with the time required for the entanglement entropy of a block with size \(L=100\) to saturate (see the yellow curve in panel (a2) of Fig. \ref{fig1}). This equivalence in their relaxation times at a given spatial scale implies that both observables are governed by the same fundamental physical mechanism, and the answer lies in the light-cone propagation of the excitations.

The time evolutions of both the correlation function and the entanglement entropy are governed by the integral \(\int p_k e^{-i(lk-\varepsilon_k t)} dk\), where \(l\) denotes either the spatial separation \(r\) or the block size \(L\). The dominant contribution arises from modes satisfying the stationary phase condition \(\partial(lk-\varepsilon_k t)/\partial k = 0\), which yields \(l = v_k t\). Here, \(v_k \equiv \partial\varepsilon_k/\partial k\) is the group velocity of the quasiparticles \cite{Rieger2011}. The fastest quasiparticles define an effective light cone, \(R = v_{lc}t\), where \(v_{lc} \equiv \max_k|\partial\varepsilon_k/\partial k|\) is the light-cone velocity, setting a strict upper bound on signal propagation.

In this picture, the quench creates a large number of excitations that can be viewed as a gas of non-interacting quasiparticles---specifically, free Jordan-Wigner fermions. These quasiparticles are created in pairs with opposite momenta, \(k\) and \(-k\), and propagate in opposite directions. Because the energy spectrum is symmetric (\(\varepsilon_k = \varepsilon_{-k}\)), they possess the same energy and propagation speed \(|v_k|\). The interference and dephasing mentioned above are precisely the results of these quasiparticles accumulating different phases \(e^{-i\varepsilon_k t}\) during propagation. 

For a given spatial scale \(l\), the fastest quasiparticles dominate the integral and participate in the interference (dephasing) in the early stage. As time evolves, progressively slower quasiparticles contribute to the interference until the bulk of the modes is involved. At this point, the dephasing process is completed, driving the correlation function to its steady state and saturating the entanglement entropy. To mathematically identify the signature of this ``bulk participation", we analyze the group velocity distribution in momentum space by setting its derivative to zero: \(\partial v_k/\partial k = \partial^2\varepsilon_k/\partial k^2 = 0\). This condition precisely locates the maximum group velocity, defining the light-cone velocity \(v_{lc}\). 

Consequently, the relaxation dynamics are entirely governed by the light cone: inside, quasiparticle phases interfere fully, driving the observables to their steady states; outside, the system remains in the transient decay regime. The relaxation time corresponds exactly to the moment the light cone traverses the relevant spatial scale \(l\). Specifically, for the correlation function, the relevant quasiparticles (particle-hole pairs) propagate with an effective relative velocity of \(2v_{lc}\) due to their opposite momentum directions. Thus, the dephasing is completed when the light cone covers the distance \(r\), yielding a relaxation time \(t_{rel}(r)=r/(2v_{lc})\). Concurrently, for the entanglement entropy, entangled quasiparticle pairs continuously cross the block boundaries. Once the light cone has completely traversed the block, all quasiparticles initially generated within it have escaped; the entropy flux ceases, and the entropy saturates to its volume-law maximum, yielding \(t_{rel}(L)=L/(2v_{lc})\). 

The light-cone analysis further reveals that the relaxation dynamics at any spatial scale \(l\) are fundamentally dictated by the same set of dominant momentum modes---specifically, those possessing the maximum group velocity. The spatial scale \(l\) merely sets the temporal duration required for these dominant modes to complete their phase interference. Because the underlying phase-mixing mechanism is universally anchored to these identical modes, the resulting decay rate \(\Gamma_{t,c}\) and growth rate \(\Gamma_{t,s}\) intrinsically emerge as independent of \(r\) and \(L\) (see Figs. \ref{fig1} and \ref{fig5}). Furthermore, the periodic long-time revivals of the correlation function and the corresponding dips in the entanglement entropy can be physically understood as quasiparticle boundary reflections. As propagating excitations reach the edges of the finite-sized system, their reflections locally re-introduce phase coherence, providing a natural hallmark of finite-size effects.

Dimensional analysis indicates that the temporal rates scale as $\Gamma_{t,c}\sim 1/\tau_c$ and $\Gamma_{t,s}\sim 1/\tau_s$
(or, including dimensionless prefactors, $\Gamma_{t,c}=k_c/\tau_c$ and $\Gamma_{t,s}=k_s/\tau_s$, where $k_c$ and $k_s$ are dimensionless parameters depending on the definitions of the correlation function and the entanglement entropy). Here, $\tau_c$ is the correlation time, i.e., the characteristic timescale over which two-point correlations persist, while $\tau_s$ denotes the entanglement-generation time, physically defined as the characteristic timescale required to generate one unit of entanglement entropy. In this term, the temporal scaling law described in Eq. \eqref{Ct_and_St} can be expressed as 
\begin{equation}\label{Ct_and_St2}
\begin{split}
\ln C(r,t) &\propto -t/\tau_c, \\
S(L,t) &\propto t/\tau_s.
\end{split}
\end{equation} 
These ratios quantify the competition between the collective propagation time and the intrinsic characteristic timescale. For the correlation function, the ratio \(t/\tau_c\) represents the factor by which the propagation time exceeds \(\tau_c\), driving a continuous exponential decay. For the entanglement entropy, the ratio \(t/\tau_s\) counts the accumulated entanglement-generation time intervals, naturally yielding a proportionally linear growth. 

Furthermore, using the light-cone velocity \(v_{lc}\), we can define the characteristic length scales
\begin{equation}\label{length}
\begin{split}
\xi_c &= 2v_{lc}\tau_c, \\
\xi_s &= 2v_{lc}\tau_s,
\end{split}
\end{equation}
where \(\xi_c\) is the correlation length, i.e., the spatial distance over which correlations persist, and \(\xi_s\) denotes the entanglement-generation length, physically defined as the characteristic block size required to generate one unit of entanglement entropy. These relations directly manifest the space--time duality:
\begin{equation}\label{Ct_and_St3}
\begin{split}
\ln{C(r,t)} &\propto -2v_{lc}t/\xi_c = -r(t)/\xi_c, \\
S(L,t) &\propto 2v_{lc}t/\xi_s = L(t)/\xi_s.
\end{split}
\end{equation}
Notably, the temporal scaling behavior during the early relaxation stage is entirely governed by the dimensionless spatial ratios \(r(t)/\xi_c\) and \(L(t)/\xi_s\). These ratios quantify the competition between the collective propagation distance and the intrinsic characteristic length. For the correlation function, \(r(t)/\xi_c\) measures the propagation distance in units of \(\xi_c\), giving rise to a continuous exponential decay. For the entanglement entropy, \(L(t)/\xi_s\) counts the accumulated number of entanglement-generation length intervals, naturally yielding linear growth.

Once the system reaches the steady state (i.e., the light cone has fully traversed the relevant scale such that \(r(t) \to r\) and \(L(t) \to L\)), these dynamic relations naturally freeze into the steady-state spatial scaling laws described in Eq. \eqref{eq:spatial_scaling}: 
\begin{equation}\label{spatial_scaling2}
\begin{split}
\ln C_{sat}(r) &\propto -r/\xi_c, \\
S_{sat}(L) &\propto L/\xi_s.
\end{split}
\end{equation}
Equivalently, via the space-time duality, the steady-state spatial scales can be recast into their temporal counterparts:
\begin{equation}\label{eq:spacetime_dual2}
\begin{split}
\ln C_{sat}(r) &\propto -t_{rel}(r)/\tau_c, \\
S_{sat}(L) &\propto t_{rel}(L)/\tau_s.
\end{split}
\end{equation}
In this complementary temporal picture, the scaling laws are governed by the dimensionless temporal ratios \(t_{rel}(r)/\tau_c\) and \(t_{rel}(L)/\tau_s\). This dual perspective elegantly demonstrates that the observable spatial scaling behaviors are a direct geometric projection of the underlying relaxation dynamics. Conversely, the steady-state spatial correlations can be used to reconstruct the dynamical evolution, providing a powerful tool to evaluate otherwise intractable complex many-body dynamics. This exact equivalence has recently been successfully employed to reconstruct complex many-body dynamics directly from equilibrium statistics \cite{Alba2017,Alba2018}.

\begin{figure}
\begin{center}
\includegraphics[width=8cm]{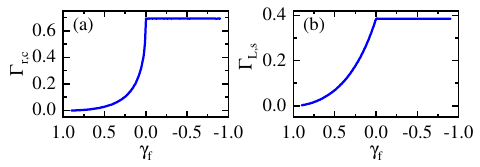} 
\caption{(Color online) The spatial rates (a) \(\Gamma_{r,c}\) and (b) \(\Gamma_{L,s}\) as functions of the post-quench anisotropic parameter \(\gamma_f\). The other parameters are fixed at \(\lambda=0\) and \(\gamma_i=1\).}
\label{fig8}
\end{center}
\end{figure}

The dependence of the temporal and spatial rates on the equilibrium phase indicates that the characteristic time and length scales are strongly phase-dependent. In the following, we use the light-cone framework to explain how the characteristic lengths (\(\xi_c\) and \(\xi_s\)) and times (\(\tau_c\) and \(\tau_s\)) depend on the equilibrium phase. 

As previously established, outside the light cone, the correlation function decays exponentially and the entanglement entropy grows linearly, due to the dephasing induced by the distinct phase accumulations of different quasiparticles. The dephasing rate determines the temporal rates \(1/\tau_c\) and \(1/\tau_s\), as well as their spatial counterparts \(1/\xi_c\) and \(1/\xi_s\). More specifically, dephasing can manifest as either spatial dephasing (at a fixed time), which dictates the characteristic length, or temporal dephasing (at a fixed distance), which dictates the characteristic time. This dephasing rate is collectively determined by the effective population of highly mobile quasiparticles and the variance (bandwidth) of their energy spectrum. The higher the population of highly mobile quasiparticles and the wider the energy spectrum, the greater the dephasing rate.

However, the same dephasing mechanism behaves very differently in space and time. To understand this clearly, let us return to the core integral kernel shared by the correlation function and entanglement entropy, \(\int p_k e^{i(kl - \varepsilon_k t)}dk\), with \(l=r\) for correlation and \(l=L\) for entanglement entropy. Here, the spatial phase \(kr\) is strictly linear in momentum \(k\), whereas the temporal phase \(\varepsilon_k t\) is dictated by the nonlinear dispersion relation. This inherent asymmetry means that the spatial and temporal phase mismatches, when integrated over \(k\), diverge fundamentally, resulting in distinct behaviors for the characteristic lengths and times. The intrinsic link bridging this difference is the light-cone velocity, which is the space-time dual relations \(\xi_c=2v_{lc}\tau_c\) and \(\xi_s=2v_{lc}\tau_s\). In this sense, \(v_{lc}\) acts as the kinematic scaling factor connecting the temporal and spatial responses. Consequently, the light-cone velocity governs the degree of discrepancy between the characteristic times and lengths, manifesting as subtle differences in both the transverse-field quench (intra- and inter-phase) and the anisotropic intra-phase quench, but leading to a significant decoupling in the anisotropic inter-phase quench.

At the critical points \(\lambda_f=1\) and \(\gamma_f=0\), the energy gap closes, dramatically enhancing the excitation probabilities across a broad momentum range. This results in a massive population of quasiparticles with large group velocities and markedly broadens the effective energy spectrum, thereby substantially shortening both the characteristic time (\(\tau_c\) or \(\tau_s\)) and the characteristic length (\(\xi_c\) or \(\xi_s\)). As the quench is driven deeper across the critical point into another phase, the initial state becomes increasingly orthogonal to the post-quench ground state. This orthogonality strongly favors the excitation of quasiparticles with high group velocities and significantly broadens the energy spectrum. Once this orthogonal condition is fully established beyond the critical point, both the population of fast quasiparticles and the spectral bandwidth become nearly invariant with respect to further increases in \(\lambda_f\) or decreases in \(\gamma_f\). Consequently, the characteristic lengths \(\xi_c\) and \(\xi_s\) are locked at their minimum values, leading to the observed plateaus in Figs. \ref{fig4} and \ref{fig8}. 

However, the light-cone velocities behave very differently during transverse-field quench dynamics and anisotropic-parameter quench dynamics. For intra-phase quenches in both protocols, the light-cone velocity increases linearly with quench strength and reaches its maximum at the critical point. Upon crossing their respective critical points, however, the light-cone velocity for the transverse-field quench remains locked at its maximum, whereas that for the anisotropic-parameter quench decreases as the quench strength increases. The decrease in the light-cone velocity slows down the temporal rates \(1/\tau_c\) and \(1/\tau_s\) (as shown in Fig. \ref{fig6}), whereas the spatial lengths \(1/\xi_c\) and \(1/\xi_s\) remain locked on the plateau. This distinction provides a direct kinematic explanation for the dramatic decoupling between the temporal and spatial behaviors in the anisotropic inter-phase quench.

\section{Conclusions} \label{Conclusions}
We have investigated the quantum quench dynamics in the one-dimensional anisotropic XY model, focusing on protocols where either the transverse field or the anisotropy parameter is suddenly changed while the other is held fixed. Specifically, we examined the relaxation of the longitudinal spin-spin correlation function and entanglement entropy within the quasiparticle picture. Following the quench, the longitudinal spin-spin correlation function decays exponentially toward its steady-state value, while the entanglement entropy grows linearly. In the steady state, the spin-spin correlation decays exponentially with spatial separation, whereas the entanglement entropy exhibits volume-law scaling, growing linearly with the subsystem size.

Their characteristic time and length scales strongly depend on the equilibrium phase. When quenched to the critical point, the vanishing energy gap dramatically enhances the excitation probabilities and markedly broadens the effective energy spectrum, thereby substantially shortening both the characteristic time and length scales. As the quench is driven deeper across the critical point into another phase, the orthogonality between the initial and post-quench ground states strongly favors the excitation of quasiparticles with high group velocities and significantly broadens the energy spectrum. This locks the characteristic lengths at their minimum values, leading to the observed plateaus.

However, due to the distinct dependencies of the quasiparticle group velocity on the transverse-field versus anisotropic inter-phase quenches, the temporal scales for these two protocols exhibit fundamentally different behaviors: the characteristic time scale locks at the plateau value for the transverse-field quench, whereas it increases linearly for the anisotropic-parameter quench. Consequently, for anisotropic-parameter quenches across the critical point, the characteristic time and length scales decouple completely. Within the quasiparticle picture, we not only provided a unified explanation for the relaxation dynamics of both entanglement and correlation, but more importantly, established a profound space-time duality: the temporal relaxation dynamics dictate the steady-state spatial scaling laws, and conversely, the steady-state spatial correlations can reconstruct the dynamical evolution. This duality provides a powerful tool to evaluate otherwise intractable complex many-body dynamics.

\section*{Acknowledgments}
This work is supported by the National Science Foundation of China (Grant No. 12604379).

\begin{appendix}
\section{The diagonalization of 1D XY model} \label{SecA}
The Hamiltonian of the one-dimensional XY model is integrable and can be mapped to a system of free fermions by applying the Jordan-Wigner transformation \cite{Lieb1961}:
\begin{equation}\label{}
  \begin{split}
    \hat{\sigma}_j^+ & =\exp\Bigl[-i\pi\sum_{j'=1}^{j-1}\hat{c}_{j'}^\dag \hat{c}_{j'}\Bigr]\hat{c}_j \\
    \hat{\sigma}_j^- & =\hat{c}_j^\dag\exp\Bigl[i\pi\sum_{j'=1}^{j-1}\hat{c}_{j'}^\dag \hat{c}_{j'}\Bigr],
  \end{split}
\end{equation}
satisfying the anticommutation relation
\begin{equation}\label{}
\begin{split}
  \{\hat{c}_{j},\hat{c}_{j'}^\dag\}=\delta_{jj'}, \\
  \{\hat{c}_{j},\hat{c}_{j'}\}=\{\hat{c}_{j}^\dag,\hat{c}_{j'}^\dag\}=0.
\end{split}
\end{equation}
It should be noted that
\begin{equation}\label{}
  \exp\Bigl[-i\pi\hat{c}_{j}^\dag \hat{c}_{j}\Bigr]=\exp\Bigl[i\pi\hat{c}_{j}^\dag \hat{c}_{j}\Bigr]=1-2\hat{c}_{j}^\dag \hat{c}_{j}=\hat{\sigma}_j^z.
\end{equation}
After the Jordan-Wigner transformation, the Hamiltonian of the system can be expressed as
\begin{equation}\label{HJW}
  \hat{H}=-\frac{J}{2}\sum_{j}\biggl[\hat{c}_{j}^\dag\hat{c}_{j+1}
  +\gamma\hat{c}_{j}^\dag\hat{c}_{j+1}^\dag+\lambda\hat{c}_{j}^\dag\hat{c}_{j}+h.c.\biggr],
\end{equation}
where we have considered the antiperiodic boundary conditions when $N$ is even and neglected the correction term related to the parity.
Consider the Fourier transformation
\begin{equation}\label{}
  \begin{split}
    \hat{c}_j & =\frac{1}{\sqrt{N}}\hat{c}_ke^{ijk}, \\
    \hat{c}_j^\dag & =\frac{1}{\sqrt{N}}\hat{c}_k^\dag e^{-ijk},
  \end{split}
\end{equation}
Eq. \eqref{HJW} can be expressed as
\begin{equation}\label{Hamiltonian}
\hat{H}=\sum_{k>0}
\begin{pmatrix} \hat{c}^\dag_{k} & \hat{c}_{-k} \end{pmatrix}
\begin{pmatrix} -\lambda-\cos k &-i\gamma\sin k \\ i\gamma\sin k & \lambda+\cos k\end{pmatrix}
\begin{pmatrix} \hat{c}_{k} \\ \hat{c}^\dag_{-k} \end{pmatrix},
\end{equation}
where $\hat{c}_{k}$ and $\hat{c}^\dag_{k}$ are respectively fermion annihilation and creation operators for mode $k=(2n-1)\pi/N$ with $n=1,2,\cdots, N/2$.

\section{Correlation function} \label{SecB}
The longitudinal spin-spin correlation function is defined as
\begin{equation}\label{}
  C(r,t)=\langle\psi(t)|\hat{\sigma}_l^x\hat{\sigma}_{l+r}^x|\psi(t)\rangle.
\end{equation}
In terms of Jordan-Wigner fermions
\begin{equation}\label{}
  C(r,t)=\mathrm{Tr}\Biggl[\hat{\rho}(t)(\hat{c}_l^\dag+\hat{c}_l)\exp\Biggl(i\pi\sum_{j=l}^{l+r-1}\hat{c}_j^\dag \hat{c}_j\Biggr)(\hat{c}_{l+r}^\dag+\hat{c}_{l+r})\Biggr],
\end{equation}
where $\hat{\rho}(t)=|\psi(t)\rangle\langle\psi(t)|$. 
In the representation diagonalizing $\hat{c}_j^\dag \hat{c}_j$, it can be verified that
\begin{equation}\label{}
  \exp(i\pi \hat{c}_j^\dag \hat{c}_j)=(\hat{c}_j^\dag+c_j)(\hat{c}_j^\dag-c_j).
\end{equation}
Defining $\hat{A}_j=\hat{c}_j^\dag+\hat{c}_j$ and $\hat{B}_j=\hat{c}_j^\dag-\hat{c}_j$, we have
\begin{equation}\label{}
  C(r,t)=\mathrm{Tr}\bigl[\hat{\rho}(t)\hat{B}_l\hat{A}_{l+1}\hat{B}_{l+1}\cdots \hat{A}_{l+r-1}\hat{B}_{l+r-1}\hat{A}_{l+r}\bigr].
\end{equation}
The complicated expression can be simplified using Wick's theorem. 
Defining $P_r=\mathrm{Tr}[\hat{\rho}(t)\hat{B}_{l}\hat{B}_{l+r}]$, $Q_r=\mathrm{Tr}[\hat{\rho}(t)\hat{A}_{l}\hat{A}_{l+r}]$ and 
$G_r=\mathrm{Tr}[\hat{\rho}(t)\hat{B}_{l}\hat{A}_{l+r}]$, the correlation function can be expressed as Pfaffians \cite{Barouch1971}:
\begin{widetext}
\begin{equation}\label{}
  C(r,t)=Pf
  \begin{vmatrix}
  & ~P_{1}~  &  ~P_{2}~    &  ~\cdots~    &  ~P_{r-1}~   & ~G_{1}~    & ~ G_{2}~    & ~ G_3~     &  ~\cdots ~   &  ~G_{r}~   \\
  &        &  ~P_{1}~    & ~ \cdots ~   &  ~P_{r-2} ~  & ~G_{0}~    & ~ G_{1}~    &  ~G_2~     &  ~\cdots ~   &  ~G_{r-1}~  \\
  &        &           &  ~\ddots~    &  ~\vdots ~   & ~\vdots~   &  ~\vdots~   &  ~\vdots~  &  ~\ddots~    &  ~\vdots~   \\
  &        &           &            & ~ P_{1} ~    & ~G_{-r+3} ~& ~G_{-r+4} ~ & ~G_{-r+5}~ &  ~\cdots ~   &  ~G_2~      \\
  &        &           &            &            & ~G_{-r+2} ~& ~G_{-r+3}~  &  ~G_{-r+4}~&  ~\cdots ~   &  ~G_1 ~   \\
  &        &           &            &            &          & ~Q_1 ~      &  ~Q_2  ~   &  ~\cdots  ~  &  ~Q_{r-1}~  \\
  &        &           &            &            &          &           &  ~Q_1  ~   & ~ \cdots ~   &  ~Q_{r-2}~ \\
  &        &           &            &            &          &           &          &  ~\ddots~    &  ~\vdots~  \\
  &        &           &            &            &          &           &          &            &  ~Q_1 ~ \\
  \end{vmatrix}.
\end{equation}
In the thermodynamic limit $N\rightarrow\infty$, $P_r$, $Q_r$ and $G_r$ can be expressed as 
\begin{equation}\label{}
  P_r=Q_r=-\frac{i}{\pi}\int_0^\pi \sin(2\varepsilon_k^ft)\sin\Delta_{\theta_k}\sin(rk)dk
\end{equation}
and
\begin{equation}\label{}
\begin{split}
  G_r&=\frac{1}{\pi}\int_0^\pi \bigl[\cos\Delta_{\theta_k}\sin\theta_k^f-\cos(2\varepsilon_k^ft)\cos\theta_k^f\sin\Delta_{\theta_k}\bigr]\sin(rk)dk \\
 & -\frac{1}{\pi}\int_0^\pi \bigl[\cos\Delta_{\theta_k}\cos\theta_k^f+\cos(2\varepsilon_k^ft)\sin\theta_k^f\sin\Delta_{\theta_k}\bigr]\cos(rk)dk, 
\end{split}
\end{equation}
where $\Delta_{\theta_k}=\theta_k^f-\theta_k^i$. 
\end{widetext}

\section{Entanglement Entropy} \label{SecC}
In Hermitian mechanics, the entanglement of the state $|\Psi_{ab}\rangle$ of systems $a$ and $b$ can be measured by the entanglement entropy $E(|\Psi_{ab}\rangle)=-\mathrm{Tr}[\hat{\rho}_a\ln\hat{\rho}_a]$, where $\hat{\rho}_a=\mathrm{Tr}_b[|\Psi_{ab}\rangle\langle\Psi_{ab}|]$. Specifically, we divide the spin chain into two parts: a block containing $L$ spins and a block containing the remaining spins, and investigate the quantum entanglement between these two blocks. For the state $\hat{\rho}(t)$, the entanglement between two blocks is defined as
\begin{equation}\label{}
  S_L=-\mathrm{Tr}[\hat{\rho}_L\ln\hat{\rho}_L],
\end{equation}
where $\hat{\rho}_L=\mathrm{Tr}_{\bar{L}}[\hat{\rho}(t)]$ is the reduced density matrix of the block of $L$ spins. $\mathrm{Tr}_{\overline{L}}$ denotes tracing out the degrees of freedom of the rest spins other than block $L$.

In order to calculate entanglement entropy, we need to define, for each site $l$ of the $N$-spin chain, two Majorana operators \cite{Vidal2003}
\begin{equation}\label{}
  \check{c}_{2l}=\Biggl(\prod_{m<l}\hat{\sigma}_m^z\Biggr)\hat{\sigma}_l^x,
  ~~\check{c}_{2l+1}=\Biggl(\prod_{m<l}\hat{\sigma}_m^z\Biggr)\hat{\sigma}_l^y
\end{equation}
Operators $\check{c}_m$ are Hermitian and obey the anticommutation relations $\{\check{c}_m,\check{c}_n\}=2\delta_{mn}$. The expectation value of $\check{c}_m$ when the system is in the state $\hat{\rho}(t)$, i.e., $\langle\check{c}_m\rangle=\mathrm{Tr}[\hat{\rho}(t)\check{c}_m]$, vanishes for all $m$ due to the $Z_2$ symmetry $(\hat{\sigma}_l^x,\hat{\sigma}_l^y,\hat{\sigma}_l^z)\rightarrow(-\hat{\sigma}_l^x,-\hat{\sigma}_l^y,\hat{\sigma}_l^z)$ of the original Hamiltonian. Majorana operators can be expressed by Fermionic creation and annihilation operators
\begin{equation}\label{}
  \check{c}_{2l}=\hat{c}_l^\dag+\hat{c}_l=\hat{A}_l,
  ~~\check{c}_{2l+1}=-i(\hat{c}_l^\dag-\hat{c}_l)=-i\hat{B}_l.
\end{equation}

In turn, the expectation values $\langle \check{c}_m\check{c}_n\rangle=\delta_{mn}+i\Gamma_{mn}$ completely characterize $\hat{\rho}(t)$, for any other expectation value can be expressed, through Wick's theorem, in terms of $\langle \check{c}_m\check{c}_n\rangle$. Matrix $\Gamma$ reads
\begin{equation}\label{GammaMatr}
  \Gamma=
  \begin{pmatrix}
  & \Pi_0       & \Pi_1      &  \cdots      & \Pi_{N-1}  \\
  & \Pi_{-1}      & \Pi_0      &  \cdots      & \Pi_{N-2}     \\
  & \vdots      & \vdots     &  \ddots      &  \vdots  \\
  & \Pi_{1-N}   & \Pi_{2-N}     &  \cdots      & \Pi_0
  \end{pmatrix},
\end{equation}
where
\begin{equation}\label{}
    \Pi_r=-i
    \begin{pmatrix}
  & \langle \check{c}_{2l}\check{c}_{2(l+r)}\rangle           & \langle \check{c}_{2l}\check{c}_{2(l+r)+1}\rangle    \\
  & \langle \check{c}_{2l+1}\check{c}_{2(l+r)}\rangle     & \langle \check{c}_{2l+1}\check{c}_{2(l+r)+1}\rangle      \\
  \end{pmatrix}.
\end{equation}
Using Wick's theorem $\Pi_r$ can be calculated as
\begin{equation}\label{}
    \Pi_r=
  \begin{pmatrix}
  & -iQ_r           & G_{-r}    \\
  & -G_r     & iP_r      \\
  \end{pmatrix}.
\end{equation}
Eliminating the rows and columns corresponding to those spins of the chain that do not belong to the block $L$, we compute the correlation matrix of the state $\hat{\rho}_L$, namely $\delta_{mn}+i(\Gamma_L)_{mn}$, where
\begin{equation}\label{GammaMatrL}
  \Gamma=
  \begin{pmatrix}
  & \Pi_0       & \Pi_1      &  \cdots      & \Pi_{L-1}  \\
  & \Pi_{-1}      & \Pi_0      &  \cdots    & \Pi_{L-2}     \\
  & \vdots      & \vdots     &  \ddots      & \vdots     \\
  & \Pi_{1-L}   & \Pi_{2-L}     &  \cdots      & \Pi_0
  \end{pmatrix}.
\end{equation}
Diagonalize $\Gamma_L$ we can obtain its eigenvalues $\pm\nu_m$ ($m=0,1,\cdots L-1$), and thus the entanglement entropy is
\begin{equation}\label{}
  S_L=\sum_{m=0}^{L-1}H_2\Bigl(\frac{1+\nu_m}{2}\Bigr)
\end{equation}
with $H_2(x)=-x\ln x-(1-x)\ln(1-x)$.

\end{appendix}

\end{document}